\ifdefined\pdfoutput
\pdfoutput=1
\fi

\documentclass[a4paper,11pt]{article}
\usepackage[margin=20mm]{geometry}
\usepackage{iftex}
\ifPDFTeX
  \usepackage[T1]{fontenc}
  \usepackage{lmodern}
  \usepackage{CJKutf8}
  
\else
  \usepackage{fontspec}
  \newfontfamily\ChineseAuthorFont{FandolSong-Regular.otf}
  
\fi
\usepackage{amsmath,amssymb}
\usepackage{graphicx}
\usepackage[compress,nospace]{cite}
\usepackage[hidelinks]{hyperref}

\newcommand{\NBCPO}{Na$_{2}$BaCo(PO$_{4}$)$_{2}$}

\hypersetup{
  pdftitle={Local Spin Dynamics in the Triangular-Lattice Spin Supersolid Candidate Na2BaCo(PO4)2},
  pdfauthor={Ying Wang, Xin Li, Le Wang, Chengyu Jiang, Kaiwen Chen, Jiachen Jiao, Bailin Chen, Jia-Wei Mei, Lei Shu}
}

\begin{document}

\begin{center}
	{\Large\bfseries Local Spin Dynamics in the Triangular-Lattice Spin Supersolid Candidate \NBCPO\par}
	\medskip
	Ying Wang$^{1}$, Xin Li$^{1,2}$, Le Wang$^{3}$, Chengyu Jiang$^{4}$, Kaiwen Chen$^{1}$, Jiachen Jiao$^{1}$, Bailin Chen$^{1}$,
	Jia-Wei Mei$^{5*}$, and Lei Shu$^{1,6*}$
		\\[3mm]\small\itshape $^{1}$State Key Laboratory of Surface Physics and Department of Physics, Fudan University, Shanghai 200433, China

		$^{2}$National Key Laboratory of Neutron Science and Technology, Mianyang 621999, China

		$^{3}$International Quantum Academy, Shenzhen, 518048, China

		$^{4}$Department of Applied Physics, KTH Royal Institute of Technology, SE-106 91 Stockholm, Sweden

		$^{5}$State Key Laboratory of Quantum Functional Materials, Department of Physics, and Guangdong Basic Research Center of Excellence for Quantum Science, Southern University of Science and Technology (SUSTech), Shenzhen 518055, China

		$^{6}$Shanghai Research Center for Quantum Sciences, Shanghai 201315, China
  \par\medskip
  \small\normalfont $^{*}$Corresponding authors. Email: meijw@sustech.edu.cn; leishu@fudan.edu.cn
\end{center}

\begin{abstract}
In a highly promising spin supersolid candidate, the triangular-lattice antiferromagnet \NBCPO\ (NBCP), a zero-field muon spin relaxation (ZF-$\mu$SR) study is reported. An enhancement of the muon relaxation rate is observed near the thermodynamically determined Berezinskii-Kosterlitz-Thouless (BKT) transition temperature ($T_N \approx 0.15$ K), {exhibiting a synchronization with the macroscopic specific heat anomaly and} consistent with the critical slowing down of local spin fluctuations near the BKT transition. At ultra-low temperatures, the muon relaxation rate saturates at a large value without static spectral features, pointing to persistent low-energy spin dynamics that complement thermodynamic, neutron, and NMR results.
\end{abstract}

\par
\noindent\textbf{DOI:} \href{https://doi.org/10.1088/1674-1056/aec850}{10.1088/1674-1056/aec850}\par

The supersolid state, an exotic quantum phase of matter that simultaneously exhibits the diagonal long-range order of a crystal (breaking translational symmetry) and the off-diagonal long-range order of a superfluid (breaking continuous $U(1)$ gauge symmetry)\cite{Leggett_can_1970}, has been a long-standing pursuit in fundamental physics. While initially sought in quantum fluids like solid $^4$He\cite{kim_probable_2004, boninsegni_colloquium_2012}, recent attention has shifted toward quantum magnetic analogues known as spin supersolids\cite{huang_emergent_2026, xu_cpl_2026, chen_cpl_2026, xi_cpl_2026}. In frustrated quantum magnets, the spin supersolid phase manifests as a coexistence of an ordered spin solid structure and a transverse spin superfluid component characterized by gapless Goldstone excitations\cite{huang_emergent_2026, xu_cpl_2026, chen_cpl_2026, xi_cpl_2026}. Triangular-lattice antiferromagnets (TLAFs) with easy-axis anisotropy are considered highly promising platforms for realizing such states due to the strong interplay between geometric frustration and quantum fluctuations\cite{melko_supersolid_2005,wessel_supersolid_2005,yamamoto_quantum_2014}.

	Recently, the cobalt-based triangular-lattice antiferromagnet \NBCPO\ (NBCP) has emerged as a highly promising and structurally well-defined candidate for realizing the spin supersolid phase\cite{sheng_two-dimensional_2022}. In this compound, the magnetic Co$^{2+}$ ions reside in a highly symmetric octahedral crystal field environment, generating an effective spin-$1/2$ Kramers doublet. Tensor-network calculations and linear spin-wave theory applied to high-field polarized states have established that NBCP is accurately described by the easy-axis XXZ Heisenberg model with a pronounced exchange anisotropy of $J_z / J_{xy} \approx 1.7$ and negligible interlayer coupling, rendering it an ideal quasi-two-dimensional quantum system\cite{sheng_two-dimensional_2022}. Compelling macroscopic evidence for the supersolid ground state in zero magnetic field (the so-called Y state) was recently unveiled through sub-kelvin thermodynamic and neutron diffraction measurements\cite{xiang_giant_2024}. The onset of this state below a Berezinskii-Kosterlitz-Thouless (BKT) transition temperature of $T_N \approx 154$ mK is accompanied by a giant magnetocaloric effect, which enables sub-kelvin demagnetization cooling driven purely by the large entropy of the highly fluctuating gapless Goldstone modes\cite{xiang_giant_2024}. Furthermore, ultra-low-temperature nuclear magnetic resonance (NMR) spectroscopy has successfully resolved the up-up-down (UUD) solid phase from the supersolid Y phase and the high-field V phase, with spin-lattice relaxation rate (1/$T_1$) data revealing $T^3$ power-law behaviors that provide compelling spectroscopic evidence for gapless excitations associated with the broken in-plane continuous symmetry\cite{xu_nmr_2025}.

	Muon spin relaxation ($\mu$SR) is an exceptionally sensitive local probe for detecting extremely weak, low-frequency spin dynamics and quantum fluctuations\cite{zhang_discovery_2018}. The implanted positive muon ($\mu^+$) directly couples to the local magnetic environment, making it uniquely capable of distinguishing between static magnetism and dynamic fluctuating ground states\cite{blundell_muon_2021}. In addition, the sensitivity of the $\mu$SR relaxation rate to transverse magnetic fields provides an ideal tool for probing the in-plane continuous $U(1)$ phase fluctuations characteristic of the spin superfluid component\cite{hillier_muon_2022}.

	Previously, a zero-field (ZF-) $\mu$SR study in polycrystalline NBCP reported an absence of static magnetism\cite{lee_temporal_2021}, posing a puzzle when contrasted with the macroscopic evidence of a thermodynamic phase transition. This discrepancy likely arises from the powder-averaging effect inherent to polycrystalline studies, which tends to average out highly anisotropic spin dynamics. This unresolved controversy necessitates a rigorous reinvestigation. To resolve this ambiguity, high-quality single crystals are employed in this study to isolate the highly anisotropic spin dynamics underlying the $Y$ state.

	In this Letter, a comprehensive ZF-$\mu$SR study on NBCP single crystals down to $20$ mK is presented. Microscopic measurements map out the continuous dynamical evolution of the system from the correlated paramagnetic state into the quantum ground state. A critical slowing down of local spin fluctuations is observed, consistent with the supersolid transition temperature $T_N \approx 154$ mK. Furthermore, in-plane persistent, high-frequency quantum zero-point fluctuations are revealed in the ultralow-temperature ground state. {In particular, the temperature evolution of the scaled microscopic muon relaxation rate ($\lambda_1^*$) exhibits a synchronization with the macroscopic specific heat ($C_m$) anomaly. This consistency bridges the microscopic-macroscopic gap, providing microscopic insight into the persistent low-energy spin dynamics in the spin supersolid candidate NBCP when considered together with neutron and NMR results.}

\begin{figure}[htbp]
  \centering
  \includegraphics[width=0.5\linewidth]{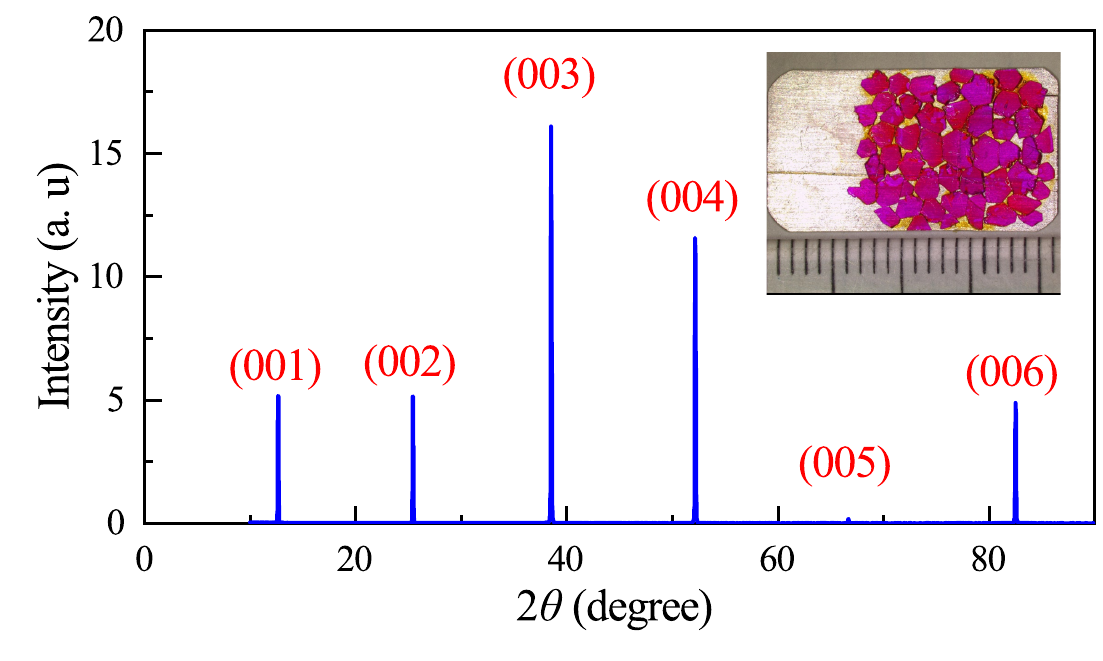}
  \caption{\textbf{Single-crystal X-ray diffraction (XRD) pattern of \protect\NBCPO.} The XRD pattern of the NBCP single crystal collected after all $\mu$SR measurements. The Miller indices of the Bragg peaks are marked. The inset photo in the upper right displays the NBCP single-crystal mosaic mounted on the silver plate for the $\mu$SR measurements. The scale on the ruler represents one millimeter per division.}
  \label{fig:xrd}
\end{figure}

	\textit{Experimental details and sample characterization.}---High-quality single crystals of the spin supersolid candidate \NBCPO\ (NBCP) were synthesized using established methods as described in Ref.\cite{sheng_two-dimensional_2022}. Considering the high sensitivity of the supersolid ground state to lattice imperfections, it is necessary to verify the structural integrity and phase purity of the crystals. Figure~\ref{fig:xrd} presents the single-crystal X-ray diffraction (XRD) pattern of the NBCP sample collected immediately following the latest $\mu$SR measurements. This pattern is in excellent agreement with the reference XRD data of the pristine as-grown crystals reported by Xiang \textit{et al.}\cite{sheng_two-dimensional_2022}. All observed Bragg reflections are sharp without any discernible shift in the peak positions, and no impurity phases are detected, confirming the high single-crystalline quality.

	\medskip For the $\mu$SR measurements, a mosaic of well-aligned single crystals was carefully assembled and mounted onto a high-purity silver (Ag) backing plate. The $\mu$SR experiments were performed using the continuous muon beam facility at the M15 instrument, TRIUMF, Canada, strictly under zero-field conditions. The incident initial muon spin polarization $\vec{P}_ \mu$ was aligned parallel to the crystallographic $c$-axis ($\vec{P}_ \mu \parallel c$), ensuring that the implanted muons are exclusively sensitive to the local intrinsic magnetic field within the $ab$-plane. To maximize the sample fraction, thin silver foils were utilized above the sample to optimize the stopping depth. The depth variation across independent measurements arises from minor adjustments of muon momentum.

	\textit{Zero-field $\mu$SR spectra and model-independent relaxation dynamics.}---Upon cooling down to the base temperature ($\sim 20$ mK), fast relaxation at early times is shown in the  ZF-$\mu$SR raw time spectra. The behaviors visibly differ from a simple single-exponential depolarization. Before fitting the spectra, to demonstrate the intrinsic spin dynamics independent of any specific functional form, a model-independent analysis is performed directly on the raw spectra by extracting the absolute asymmetry loss within three distinct time windows: the early loss [$A(0.01\ \mu\text{s}) - A(0.30\ \mu\text{s})$], late loss [$A(0.30\ \mu\text{s}) - A(6.0\ \mu\text{s})$], and total loss [$A(0.01\ \mu\text{s}) - A(6.0\ \mu\text{s})$].

	As summarized in Table~\ref{tab:loss_cal} for the three independent measurements, NBCP exhibits a remarkably consistent physical picture at ultralow temperatures ($T \le 0.1$ K): a massive early-time depolarization is universally observed, with the early loss reaching exceptionally high values ranging from $\sim 0.11$ to $0.15$. This strong early decay dominates the overall relaxation, contributing to a large total asymmetry loss. The exact magnitudes of the early and late loss exhibit apparent variations among the measurements. This may be related to the changes of muon stopping depth (discussed in Appendices~\ref{app:srim} and~\ref{app:surface}). Upon warming to the paramagnetic state (e.g., 1.753 K in Measurement I), the strong early loss is significantly suppressed to $0.091(5)$, and the relaxation weight noticeably shifts toward the later time scale, which increases to $0.075(16)$. This model-independent metric unequivocally demonstrates that the relaxation is distributed across different time scales and thereby justifies the necessity of a multi-component description.

\begin{table}[htbp]
  \centering
  \caption{Model-independent absolute asymmetry loss evaluated across defined time intervals for three independent measurements on the NBCP single crystals. {Note: The values in this table are extracted directly from raw spectral differences without curve fitting. The slightly negative values at $0.1\text{ K}$ and $0.898\text{ K}$ reflect late-time statistical counting fluctuations and are statistically indistinguishable from zero.}}
  \label{tab:loss_cal}
  \footnotesize
  \begin{tabular}{ccccc}
			\hline\hline\hline
			Measurements & Temperature & Early Asymmetry Loss & Late Asymmetry Loss & Total Asymmetry Loss \\
			& & (0.01--0.30 $\mu$s) & (0.30--6.0 $\mu$s) & (0.01--6.0 $\mu$s) \\
			\hline
			I  & 0.021 K & 0.152(5)  & 0.035(15) & 0.187(14) \\
			& 0.031 K & 0.145(6)  & 0.032(17) & 0.178(17) \\
			& 0.047 K & 0.147(6)  & 0.034(18) & 0.181(18) \\
			& 0.057 K & 0.153(9)  & 0.058(29) & 0.21(3) \\
			& 0.08 K  & 0.152(6)  & 0.007(17) & 0.159(17) \\
			& 0.1 K   & 0.151(6)  & $-0.013(18)$ & 0.138(18) \\
			& 1.753 K & 0.091(5)  & 0.075(16) & 0.166(15) \\
			\hline
			II& 0.099 K & 0.132(6)  & 0.094(17) & 0.226(17) \\
			& 0.233 K & 0.139(6)  & 0.053(17) & 0.192(17) \\
			& 0.392 K & 0.124(6)  & 0.102(17) & 0.226(17) \\
			& 0.703 K & 0.115(6)  & 0.073(17) & 0.188(17) \\
			\hline
			III & 0.053 K & 0.117(6)  & 0.067(16) & 0.184(16) \\
			& 0.066 K & 0.107(6)  & 0.097(18) & 0.204(18) \\
			& 0.118 K & 0.122(6)  & 0.083(17) & 0.206(17) \\
			& 0.158 K & 0.111(6)  & 0.049(17) & 0.160(17) \\
			& 0.299 K & 0.133(16) & 0.085(47) & 0.219(47) \\
			& 0.898 K & 0.105(22) & $-0.014(59)$ & 0.091(60) \\
			\hline\hline\hline
	\end{tabular}
\end{table}

\begin{figure}[htbp]
  \centering
  \includegraphics[width=\linewidth]{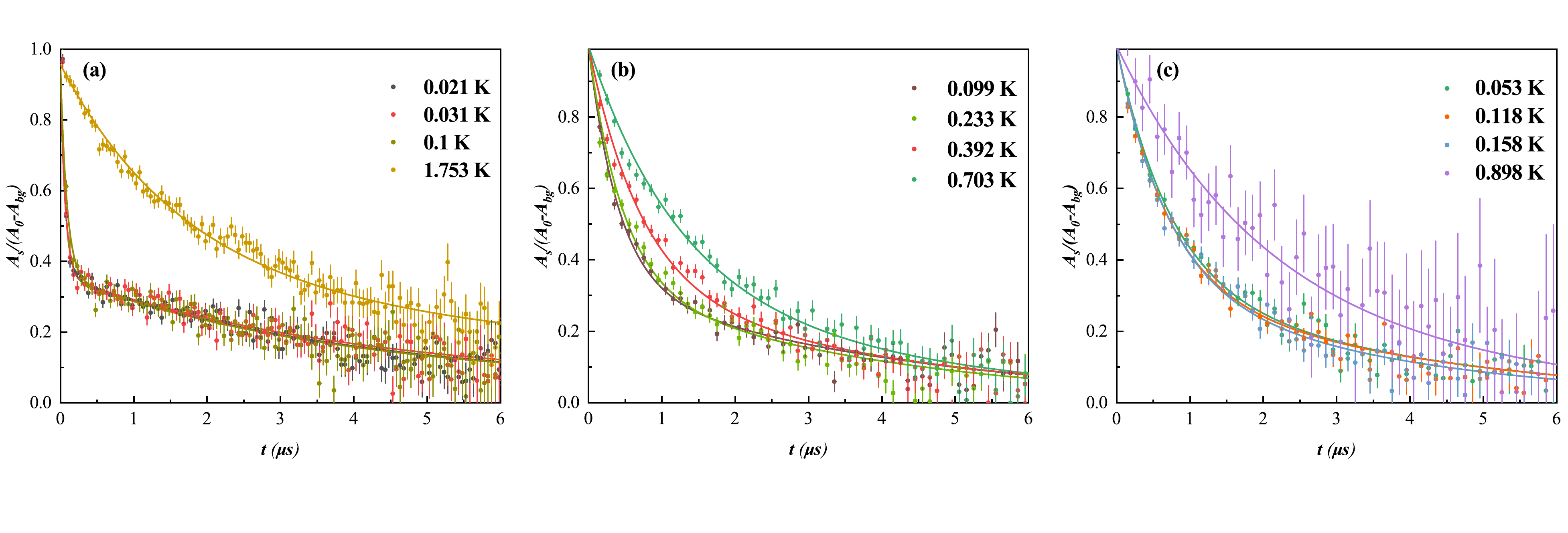}
  \caption{\textbf{ZF-$\mu$SR time spectra of \protect\NBCPO.} The normalized sample asymmetry, $A_{\rm{s}}/A_{\rm{s}}(0)$, is shown as a function of time. (a), (b) and (c) are from Measurement I, II and III, respectively. The scatter points represent the collected experimental data, and the solid lines denote the corresponding fitting results using {Eq.~\eqref{eq:asymmetry}}.}
  \label{fig:asymmetry}
\end{figure}

	\textit{Two-exponent fitting and extracted relaxation rates.}---Driven by the distributed relaxation across different time scales revealed above, a two-component dynamic exponential relaxation model is employed to quantitatively describe the depolarization spectra:
	\begin{equation}
  \label{eq:asymmetry}
		A(t)=A_{0}f_{\rm{s}}(f_{1} e^{-\lambda_{1} t} + f_{2}e^{-\lambda_{2} t}) + A_{\mathrm{bg}},
	\end{equation}
	where $A_0$ is the initial asymmetry, and $f_{\rm{s}}$ stands for the fraction of the sample signal. Parameters $\lambda_{1}$ and $\lambda_{2}$ represent the large and small relaxation rates; $f_{1}$ and $f_{2}$ are fixed at $0.67$ and $0.33$, respectively, based on preliminary unconstrained fits. {The background signal is defined as $A_{\mathrm{bg}} = A_{0}(1 - f_{\rm{s}})$, which originates from muons stopping in the silver plate and silver foil used for sample mounting. 	To ensure fitting stability in Eq.~\eqref{eq:asymmetry}, the sample fraction $f_{\rm{s}}$ was evaluated using a global fitting protocol, constrained as a single, temperature-independent global parameter within each measurement.} The time evolutions of the normalized sample asymmetry from three measurements are presented in Fig.~\ref{fig:asymmetry}.

	\medskip

\begin{figure}[htbp]
  \centering
  \includegraphics[width=0.8\linewidth]{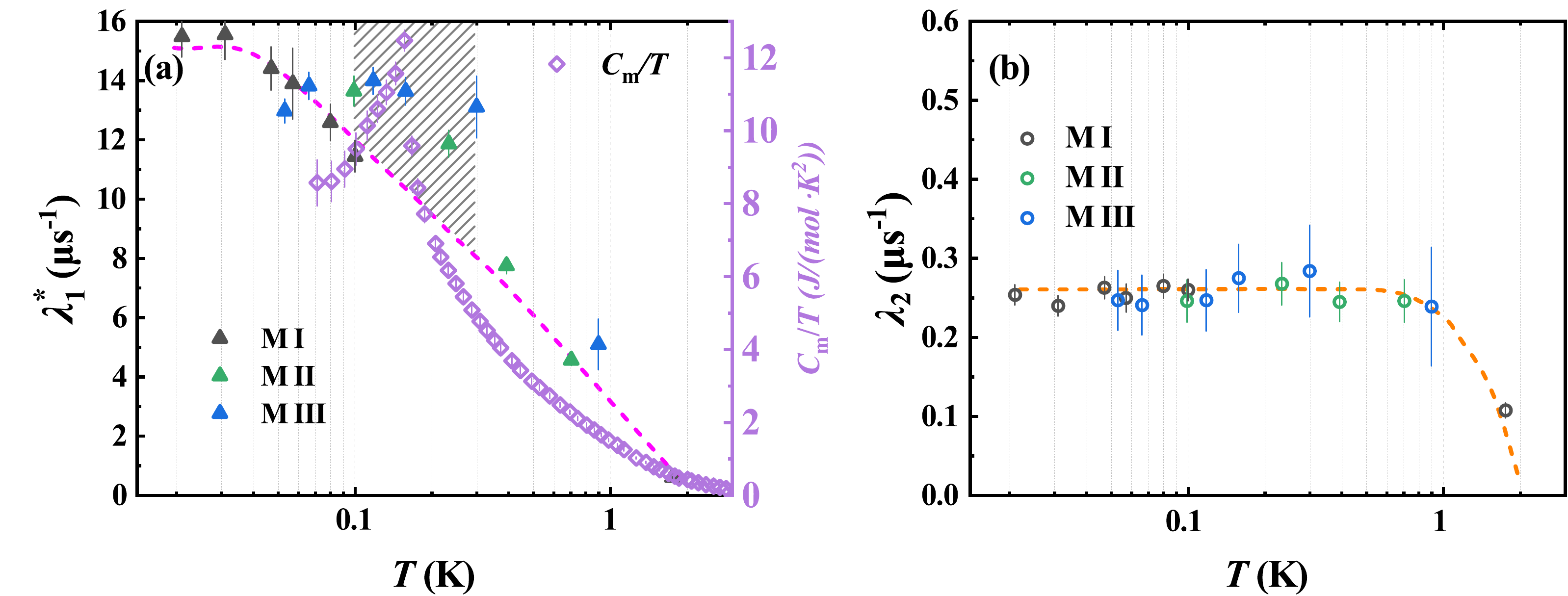}
  \caption{\textbf{Unified zero-field spin dynamics of \protect\NBCPO\ ($\vec{P}_\mu \parallel c$).} \textbf{(a)} Temperature dependence of the large relaxation rate $\lambda^{*}_{1}$ (scaled $\lambda_{1}$, left axis) and the magnetic specific heat $C_m/T$ (right axis, hollow purple squares from Ref.\cite{sheng_two-dimensional_2022}). The pink dashed line serves as a guide to the baseline trend of $\lambda^{*}_{1}$, while the slanted shaded area marks the temperature range where $\lambda^{*}_{1}$ is enhanced. \textbf{(b)} Temperature dependence of the small relaxation rate $\lambda_{2}$. The orange dashed line is a guide to the eye.}
  \label{fig:relaxation}
\end{figure}

	From the fits, the absolute values of $\lambda_{1}$ reveal differences between measurements. These differences originate from minor adjustments in muon momentum, which altered the muon stopping depth from the bulk toward the surface. Near the surface, spin fluctuations are strongly suppressed by structural defects, which explains the observed variations in $\lambda_1$ (Appendices~\ref{app:srim} and~\ref{app:surface}). To construct a unified dynamical profile, a cross-calibration was performed using data within overlapping temperature regions, yielding scaling factors of $\sim 5.5$ for Measurement II and $\sim 9.5$ for Measurement III ($\lambda_{1}$ of Measurement I remains unscaled). The resultant unified temperature evolution of the scaled $\lambda^{*}_{1}$ and unscaled $\lambda_{2}$ is plotted in Fig.~\ref{fig:relaxation}. Here, the scaled $\lambda^{*}_{1}$ primarily illustrates the overarching dynamical trends across the full temperature range. This is overlaid with the magnetic specific heat divided by temperature $C_m/T$ on the right axis.

	\textit{Justification of fast fluctuation limit.}---Before examining the physical implications of these temperature-dependent rates, it is crucial to check the dynamics of the system. In the raw spectra down to the base temperature ($\sim 20$ mK), the complete absence of Gaussian depolarization behavior or static Kubo-Toyabe features implies that the system resides within the motional narrowing regime (the fast fluctuation limit)\cite{yaouanc_muon_2011}. To quantitatively justify this, the thermal fluctuation frequency was verified against the fitted rates. In the high-temperature paramagnetic regime ($T \gg J_{\rm{eff}}$), a mean-field approximation for the effective spin-1/2 triangular lattice yields a characteristic fluctuation frequency of $\nu = \sqrt{z} J_{\rm{eff}} S / h$\cite{uemura_spin_1994}. In this triangular lattice, the coordination number $z=6$. With exchange interactions determined as $J_{xy} = 0.882~\mathrm{K}$ and $J_{z} = 1.451~\mathrm{K}$\cite{sheng_two-dimensional_2022}, the spatially isotropic effective coupling $J_{\rm{eff}} = (2J_{xy} + J_z)/3 \approx 1.07~\mathrm{K}$\cite{blundell_magnetism_2001, abragam_electron_2012} yields a thermal fluctuation rate $\nu \approx 2.7 \times 10^{10}$ Hz. Using the fitted high-temperature relaxation rates (e.g., at $1.75~\mathrm{K}$, $\lambda_{1} \approx 0.6\ \mu\text{s}^{-1}$ and $\lambda_{2} \approx 0.1\ \mu\text{s}^{-1}$), the local static field distribution width can be inversely deduced as $\Delta = \sqrt{\lambda^{\rm ZF} \nu / 2}$. This yields $\Delta_1 \approx 9.0 \times 10^7\ \text{s}^{-1}$ and $\Delta_2 \approx 3.7 \times 10^7\ \text{s}^{-1}$. In both components, the motional narrowing condition $\Delta \ll \nu$ is rigorously satisfied.

\begin{figure}[htbp]
  \centering
  \includegraphics[width=0.75\linewidth]{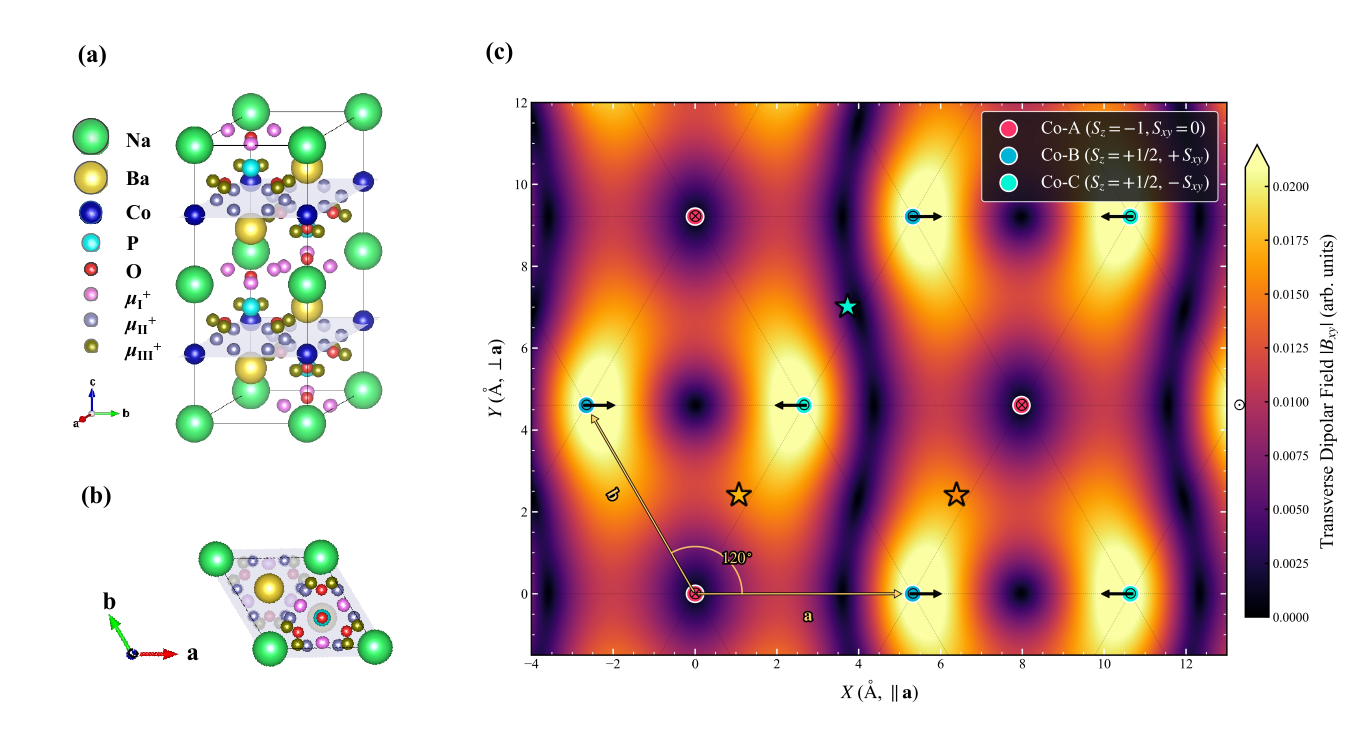}
  \caption{\textbf{Microscopic muon stopping sites and real-space simulated transverse magnetic landscape in \protect\NBCPO.} (a) A perspective view of the crystal structure illustrating the calculated muon sites relative to the magnetic $\text{Co}^{2+}$ layers. (b) Top-down view projected along the crystallographic $c$-axis. {(c) Real-space Cartesian $(X, Y)$ landscape of the transverse dipolar field ($|B_{xy}|$) at the global energy minimum Site I plane ($z=0.004c$) in the $\sqrt{3}\times\sqrt{3}$ $Y$ state. The crystallographic unit cell ($\mathbf{a}, \mathbf{b}$ axes with $\gamma=120^\circ$) is outlined by dashed lines. The positions of the $\text{Co}^{2+}$ ions from the adjacent $z=0.5c$ triangular lattice, along with their projected in-plane spin components, are superimposed on the plot as red (Co-A: $S_z = -1, S_{xy} = 0$), blue (Co-B: $S_z = +0.5, +S_{xy}$), and green (Co-C: $S_z = +0.5, -S_{xy}$) circles. Three translationally equivalent Site I positions across adjacent unit cells split into two strong-field environments (yellow stars, $2/3$ fraction, yielding $\lambda_1$) and one geometrically canceled node (green star, $1/3$ fraction, yielding $\lambda_2$).}}
  \label{fig:muon-sites}
\end{figure}

	\textit{Microscopic muon stopping sites.}---{To physically anchor the spatial origins of the two distinct relaxation components ($\lambda_{1}$ and $\lambda_{2}$) extracted from Eq.~\eqref{eq:asymmetry}}, muon stopping site calculations were performed with the \textit{MuFinder} application\cite{Huddart_Mufinder_2022} using the \textit{CASTEP} programme\cite{Stewart_first_2005}. The candidate stopping sites and relative electrostatic energies are summarized in Table~\ref{tab:muon_sites}, with locations illustrated in {Fig.~\ref{fig:muon-sites}(a,b)}. The global lowest-energy site (Site I) is located at fractional coordinates $(0.463, 0.523, 0.004)$, midway between the magnetic $\text{Co}^{2+}$ layers, with a relatively large distance to the nearest $\text{Co}^{2+}$ ions $r_1 \approx 4.364\ \text{\AA}$. The metastable local energy minimum (Site II) is identified at $(0.334, 0.363, 0.474)$, positioned in close proximity to the $\text{Co}^{2+}$ planes with a much smaller atomic distance $r_2 \approx 1.867\ \text{\AA}$ to the nearest $\text{Co}^{2+}$ ions. A third intermediate site (Site III) is found at $z=0.314$.

\begin{table}[htbp]
  \centering
  \caption{The three identified crystallographic muon stopping sites in \protect\NBCPO.}
  \label{tab:muon_sites}
  \footnotesize
  \begin{tabular}{ccc}
		\hline\hline\hline
		Muon site & Coordinates & Energy (eV)\\
		\hline
		I {(Global min.)} & (0.463, 0.523, 0.004) & 0.000 \\
		II & (0.334, 0.363, 0.474) & 0.349\\
		III & (0.717, 0.760, 0.314) & 0.583 \\
\hline\hline\hline
\end{tabular}
  \par\smallskip
  The electrostatic energies are given with respect to the lowest-energy calculation. Fractional coordinates are given in terms of the conventional unit cell.\par
\end{table}

	{Since the system resides in the motional narrowing limit, the relaxation rate scales approximately as $\lambda \propto \langle \Delta B_{xy}^2 \rangle \propto |B_{xy}|^2$\cite{foronda_anisotropic_2015, yaouanc_muon_2011}. To clarify the microscopic origin of the two distinct relaxation components and their temperature evolution, we performed local dipole-field simulations using the three-sublattice $Y$-state spin configuration of NBCP\cite{xiang_giant_2024, gao_spin_2022, xu_nmr_2025}, adopting the commensurate zero-net-magnetization sublattice moments (for sublattices Co-A, Co-B, and Co-C,  $S_z \propto -1$, $+0.5$, and $+0.5$, respectively; on Co-B and Co-C, the in-plane components $\pm S_{xy}$ are anti-aligned). Incorporating this $\sqrt{3} \times \sqrt{3}$ $Y$-state supercell unveils a self-consistent magnetic splitting mechanism that naturally accounts for the fixed $2:1$ signal fractions ($f_1=0.67$ and $f_2=0.33$ in Eq.~\eqref{eq:asymmetry}). The implanted muons predominantly occupy the single global minimum electrostatic site (Site I, $E = 0.000\text{ eV}$). }

	\medskip

	{Figure~\ref{fig:muon-sites}(c) shows a real-space $(X, Y)$ Cartesian supercell map at $z = 0.004c$. Translational symmetry breaking in the $Y$ state splits one crystallographic site into three magnetically inequivalent environments in adjacent unit cells. Because muons stop randomly at the three sublattice sites, $2/3$ of the stopping events (two yellow stars in Fig.~\ref{fig:muon-sites}(c), corresponding to environments A and B) yield a robust transverse dipolar field ($|B_{xy}| \approx 0.0146\text{--}0.0158$), corresponding to the fast component $\lambda_1$. For the remaining $1/3$ of the muons (green star in Fig.~\ref{fig:muon-sites}(c); environment C), the muon sits near a high-symmetry saddle point between Co-B and Co-C ions with antiparallel in-plane moments ($\pm S_{xy}$); the nearest-neighbor Co-A ions have zero in-plane moment ($S_{xy}=0$). This approximate local inversion symmetry causes strong cancellation of the transverse dipolar fields at the saddle point, suppressing $|B_{xy}|$ to $\approx 0.0032$ (arb. units) and giving the slow component $\lambda_2$. This splitting leads to a squared-field ratio of $\langle |B_{xy,\mathrm{A,B}}|^2 \rangle / |B_{xy,\mathrm{C}}|^2 \approx 22.2$, capturing the disparity of the magnitude of in-plane fields underlying the experimental $\lambda_1 / \lambda_2$ ratio.}

	\textit{Spin dynamics and BKT transition.}---With the fast fluctuation limit verified {and the microscopic geometric framework established}, we now turn to the physical significance of the relaxation rate evolution presented in Fig.~\ref{fig:relaxation}. Below $T = 1.70~\mathrm{K}$, both $\lambda_{1}$ and $\lambda_{2}$ first show a concurrent increase, indicating that thermal fluctuations are gradually suppressed and short-range spin correlations between adjacent $\text{Co}^{2+}$ ions begin to develop. Below $1~\mathrm{K}$, however, a stark dynamical bifurcation emerges.

The small rate $\lambda_2$ plateaus below 1~K [Fig.~\ref{fig:relaxation}(b)]. {Its insensitivity to the BKT critical slowing down naturally stems from the $Y$-state magnetic splitting established in the preceding analysis. In the Moriya-Redfield formalism, the relaxation rate follows $\lambda(T) \propto \sum_{\mathbf{q}} |F(\mathbf{q})|^2 S(\mathbf{q}, \omega \to 0)$, where $|F(\mathbf{q})|^2$ denotes the wavevector-dependent transverse dipolar form factor and $S(\mathbf{q}, \omega \to 0)$ is the quasi-elastic dynamical spin structure factor\cite{moriya_nuclear_1955, yaouanc_muon_1997}. For the $1/3$ fraction of muons near the geometrically canceled node (Site I-C), destructive interference from anti-aligned in-plane moments causes this form factor to vanish at the three-sublattice ordering wavevector $\mathbf{Q} = (1/3, 1/3, 0)$ (i.e., $|F(\mathbf{Q})|^2 \to 0$). This geometric filtering blinds $\lambda_2$ to the diverging $\mathbf{q} = \mathbf{Q}$ critical fluctuations, leaving it sensitive only to non-critical background fluctuations.

In sharp contrast, the scaled large rate $\lambda_1^*$ continuously increases and exhibits a broad enhancement across $0.1\text{--}0.3~\mathrm{K}$ [Fig.~\ref{fig:relaxation}(a)], coinciding with the transition at $T_N \approx 0.15~\mathrm{K}$ to the spin supersolid $Y$ state\cite{xiang_giant_2024, sheng_two-dimensional_2022}. In this quasi-2D system, the diverging in-plane correlation length breaks the continuous $U(1)$ symmetry, where the $\lambda_1^*$ enhancement reflects the critical slowing down of phase fluctuations ($\tau_c \rightarrow \infty$)\cite{hohenberg_theory_1977}. Specifically, rather than exhibiting a sharp critical divergence typical of a conventional 3D transition, the $\lambda_1^*$ enhancement displays a broad profile that closely tracks the magnetic specific heat ($C_m/T$) anomaly\cite{sheng_two-dimensional_2022, xiang_giant_2024}. Since this broad $C_m/T$ peak has been thermodynamically established as the signature of continuous entropy release from BKT vortex unbinding\cite{xiang_giant_2024}, their dynamical synchronization strongly associates the microscopic $\mu$SR response with the BKT mechanism.

	Notably, while NMR studies on quasi-2D TLAFs confirm that realistic BKT dynamics manifest as an extended crossover region\cite{hu_evidence_2020, xu_nmr_2025}, our zero-field $\lambda_1^*$ enhancement spans a slightly broader temperature window ($0.1\text{--}0.3~\mathrm{K}$) than the finite-field $1/T_1$ anomaly\cite{xu_nmr_2025}. This additional instrumental broadening possibly arises from two experimental factors: (i) spatial averaging across our multi-crystal mosaic (Fig.~\ref{fig:xrd} inset) and muon stopping-depth straggling between the bulk and defect-pinned surface layers (Appendices~\ref{app:srim} and~\ref{app:surface}); and (ii) distinct probing regimes, as zero-field $\mu$SR directly senses ultraslow ($\text{MHz}$) short-range vortex fluctuations without an external field, whereas finite-field NMR probes spectral weight at the nuclear Larmor frequency $\omega_L$\cite{xu_nmr_2025, yaouanc_muon_2011}.}

	Upon cooling into the ultralow-temperature ground state ($T < 0.03~\mathrm{K}$), thermal fluctuations are highly suppressed as the temperature falls well below the exchange energy scale ($T \ll J$). While conventional frustrated magnets would typically undergo static spin freezing---characterized by a Gaussian depolarization and a subsequent $1/3$ recovery tail---the raw zero-field time spectra of \NBCPO\ preserve an exponential line shape, and both relaxation rates ($\lambda_{1}$ and $\lambda_2$) persist at dynamic plateaus. According to the $\mu$SR geometric selection rules, with the initial muon polarization $\vec{P}_\mu \parallel c$, the muons are exclusively sensitive to transverse fluctuations in the $ab$-plane ($B_x, B_y$) and ``blind'' to the longitudinal static field ($B_z$) generated by the $S_z$ solid order\cite{hillier_muon_2022}. Therefore, the persistent low-temperature relaxation points to the low-energy spin dynamics expected in the spin supersolid candidate \NBCPO. While quantum zero-point phase fluctuations of the gapless Goldstone modes may contribute to the dynamic relaxation observed at the absolute zero limit, ZF-$\mu$SR alone cannot distinguish them from other low-energy excitations.

	\textit{Summary.}---In summary, we present a comprehensive zero-field $\mu$SR study of the triangular-lattice antiferromagnet \NBCPO\ (NBCP) down to $\approx 20$ mK, providing a local dynamical perspective on the spin supersolid candidate. An enhancement of the scaled large relaxation rate ($\lambda_1^*$) is observed from $0.1~\mathrm{K}$ to $0.3~\mathrm{K}$ in synchronization with the specific heat anomaly, consistent with the critical slowing down of spin fluctuations across the Berezinskii-Kosterlitz-Thouless transition regime ($T_N \approx 154$ mK). Crucially, the $Y$-state sublattice splitting of the lowest-energy muon site naturally accounts for the $2:1$ two-component relaxation dynamics and the dynamic decoupling of the slow component. In the ground state under ultralow temperatures ($T < 0.03~\mathrm{K}$), the persistence of the dynamic relaxation points to persistent low-energy spin dynamics that complement existing evidence for spin supersolidity in NBCP.

	\textit{Acknowledgements.}---This work is based on experiments performed at the TRI-University Meson Facility (TRIUMF), Vancouver, Canada. Lei Shu acknowledges support from the National Key Research and Development Program of China (Grant No.~2022YFA1402203) and the Shanghai Municipal Science and Technology Major Project (Grant No.~2019SHZDZX01). Jia-Wei Mei acknowledges support from the National Natural Science Foundation of China (Grant Nos. 12474143), the National Key Research and Development Program of China (Grant No. 2021YFA1400400), the Shenzhen Fundamental Research Program (Grant Nos. JCYJ20220818100405013 and JCYJ20230807093204010), and the Guangdong Provincial Quantum Science Strategic Initiative (Grant No. GDZX2401010). Xin Li thanks the National Natural Science Foundation of China (Grant No.~U2330104).


\clearpage
\appendix
\section*{Supplementary Material}
\setcounter{table}{0}
\renewcommand{\thetable}{S\arabic{table}}
\renewcommand{\theHtable}{supp.\arabic{table}}

\section{Muon Implantation Profile Simulation (SRIM)}
\label{app:srim}

Due to objective limitations, this experiment could not be completed in a single measurement run. As described in the main text, the differences in the rate $\lambda_{1}$ among the measurements are correlated with changes in the muon stopping depth caused by adjusted muon momentum. To verify the exact stopping distribution of the incident surface muons within the \NBCPO\ single crystals, Monte Carlo simulations were performed using the SRIM code\cite{ziegler_srim_2010}. The positive muon ($\mu^+$) was modeled as a hydrogen ion with a modified mass of 0.113~amu to accurately replicate lepton kinematics.

During the experiments, the samples were covered with Ag foils to further decelerate the incident muons. Each Ag foil is of 25~$\mu$m thickness. The typical actual thickness of our crystals is less than 0.3~mm. The crystallographic density of \NBCPO\ is calculated as 4.18~g/cm$^3$, and the silver density is estimated as 10.63~g/cm$^3$ according to Ref.~\cite{smith_low-temperature_1995}. Based on these conditions, the SRIM calculation yields the average projected ranges $R_p$ with longitudinal straggling $\Delta R_p$ for selected muon momenta, as summarized in Table~\ref{tab:srim}.

The larger muon momentum in Measurement I (M I) allows the incident muons to penetrate deeper. It should be noted that while the actual sample thickness is less than 300~$\mu$m, the SRIM-calculated projected range $R_p$ for M I noticeably exceeds this value.
Complete penetration of the NBCP crystals can be ruled out, as the high fraction of the fast relaxation signal in the asymmetry spectra distinctly differs from the typical Ag background signal. There are some possible reasons for this discrepancy. Standard SRIM simulations rely on idealized, static amorphous models that inherently underestimate practical energy losses\cite{ziegler_srim_2010}. Specifically, SRIM neglects the enhanced particle scattering caused by micro-roughness and defects of the Ag foils, as well as slight deviations of the actual single-crystal density or uncorrected bonding effects compared to theoretical values, which can cause the calculated penetration depth to be larger than the actual value\cite{ziegler_srim_2010,posselt_channeling_1994}.

In contrast, the smaller muon momentum in M II and M III significantly reduces the projected range. Consequently, the muons stop at shallower depths immediately after passing through the top Ag foils, meaning the $\mu$SR signal might be dominated by the near-surface lattice. Furthermore, a comparison between M II and M III reveals the specific impact of the deceleration medium. Although their simulated central projected ranges ($R_p$) in the sample are extremely close, M III utilizes two Ag foils (50~$\mu$m in total) compared to the single foil (25~$\mu$m) in M II. This thicker deceleration layer can introduce more longitudinal straggling and transverse beam divergence. As a result, the muon stopping profile in M III is broadened, causing a larger fraction of muons to be trapped in the defect-rich surface dead layer or crystal edges. This effectively suppresses the overall fluctuation signal, leading to the observed lower relaxation rate $\lambda_1$ in M III compared to M II.

As detailed in Appendix~\ref{app:surface}, this transition from pristine-bulk-dominated (M I) to surface-dominated (M II and M III) implantation contributes to the maximized intrinsic rate $\lambda_1$ observed in M I and the corresponding signal attenuation across the subsequent runs.

\begin{table}[htbp]
  \centering
  \caption{Simulated stopping parameters for incident positive muons in \protect\NBCPO\ at experimental setups. The muon momenta for the measurements are obtained from the instrument scientists after the experiments. The thickness of each Ag foil is 25~$\mu$m. The sample \protect\NBCPO\ is modeled with a sufficient thickness (400~$\mu$m) to contain the distribution.}
  \label{tab:srim}
  \footnotesize
  \begin{tabular}{ccccc}
		\hline\hline\hline
	Measure No. & Muon Momentum & Muon Kinetic Energy & Silver Foils& Projected Range in NBCP\\
&&&&  ($R_p$) \\
		\hline
	M I & 29.30$\pm$0.47 MeV/$c$& 3.86--4.11 MeV  & 50 $\mu$m & 332(31)--381(30) $\mu$m\\
		M II & 26.96$\pm$0.43 MeV/$c$& 3.28--3.49 MeV  & 25 $\mu$m  & 275(23)--313(23) $\mu$m \\
		M III & 28.13$\pm$0.45 MeV/$c$& 3.56--3.80 MeV  & 50 $\mu$m  &  274(27)--320(30) $\mu$m \\
		\hline\hline\hline
\end{tabular}
\end{table}

\section{Spatial Inhomogeneity and the Fragility of \texorpdfstring{$U(1)$}{U(1)} Symmetry}
\label{app:surface}

The physical mechanism underlying the depth-dependent attenuation described above stems from the extreme topological fragility of the spin supersolid ground state. Real single crystals possess a continuous spatial gradient of microscopic lattice strain and structural defects near the surface boundary \cite{luth_solid_2010}. When muons stop deep within the perfect bulk phase, the frustrated spin network is intact, and the gapless superfluid zero-point fluctuations are fully manifested. This yields the intrinsic, maximal dynamic relaxation rate.

Conversely, as the muon ensemble shifts toward the surface, it samples an intermediate transition zone where the local crystal field symmetry is increasingly distorted. These local structural defects act as random anisotropic fields that explicitly break the otherwise spontaneously broken fragile $U(1)$ continuous symmetry down to a discrete $\mathbb{Z}_n$ symmetry \cite{shen_universal_2024}. While the local superfluid order can persist, this explicit symmetry breaking can heavily pin the phase coherence, opening a finite pseudo-Goldstone gap in the low-energy excitation spectrum\cite{huang_dissipationless_2025}. Consequently, the low-energy spectral density of the transverse spin fluctuations is drastically suppressed. The $\mu$SR relaxation rate captures these damped quantum spin dynamics, reflecting a suppressed superfluid state near the sample surface.

Applying the scaling factors extrapolates these attenuated boundary rates back to the intrinsic pristine bulk limit. Strikingly, the small rate $\lambda_{2}$ remains depth-independent and insensitive to these defects; because this component originates from the geometrically canceled node (Site I-C) where low-energy $\mathbf{q} = \mathbf{Q}$ superfluid fluctuations are filtered out, it remains predominantly anchored to higher-energy background correlations.

\end{document}